\documentclass[letterpaper,journal]{IEEEtran}
\usepackage{amsmath,amsfonts,graphicx,algorithm,algorithmic,array}
\newdimen\NBLheavyrule\NBLheavyrule=0.08em\newdimen\NBLlightrule\NBLlightrule=0.05em
\newdimen\NBLaboverule\NBLaboverule=0.4ex\newdimen\NBLbelowrule\NBLbelowrule=0.65ex
\def\toprule{\noalign{\hrule height\NBLheavyrule\vskip\NBLbelowrule}}
\def\midrule{\noalign{\vskip\NBLaboverule\hrule height\NBLlightrule\vskip\NBLbelowrule}}
\def\bottomrule{\noalign{\vskip\NBLaboverule\hrule height\NBLheavyrule}}
\usepackage{cite}
\newcommand{\NBLauthorblock}{\author{Bozhi~Wang and Min~Lin\thanks{The decoder uses the node-referenced row state of arXiv:2612.01995. The authors are with the School of Communication and Information Engineering, Shanghai University, Shanghai 200444, China.}}}
\newcommand{\NBLheadauthors}{Wang and Lin: }
\newcolumntype{L}[1]{>{\raggedright\arraybackslash}p{#1}}
\newcommand{\est}[1]{\ifmmode #1^{*}\else #1\textsuperscript{*}\fi}
\newcommand{\fig}[2][\columnwidth]{\includegraphics[width=#1]{figures/#2.pdf}}
\title{Node-Level Selection of Write-Back Candidates for Column-Layered Non-Binary LDPC Decoding}
\NBLauthorblock
\begin{document}
\bstctlcite{IEEEexample:BSTcontrol}
\markboth{Author preprint}{\NBLheadauthors Node-Level Selection of Write-Back Candidates}
\maketitle
\begin{abstract}
The per-edge write-back rule in column-layered TMM decoding searches the same candidate set once for each edge of a node. To avoid this repetition, the proposed decoder reuses the node's decision comparisons to select the two next-best symbols by posterior cost once per visit. Each edge still computes its own write-back costs, and subtracting its row contribution may change the ranking. An order-gap condition identifies exactly when all edges would nevertheless select the shared pair. For each selected alternative and each remaining nondecision candidate, the posterior cost gap must exceed the largest reduction in that gap due to any row; equality suffices if candidate order favors the selected alternative. To assess the effect of local disagreements on frame decoding, simulations compared the two rules on three GF(32) codes. The two FER curves nearly coincided for each code. In hardware, the shift network folds the half-block offset into the shift amount and prunes unused paths. Together these changes reduce die area by 4.3\% relative to full-column alignment in the same decoder. For the (837, 726) code at a common 8-iteration limit, the 28~nm decoder has a calculated information throughput of 5.27~Gb/s. Its area efficiency is 2.8 times the highest among the published implementations in this comparison.
\end{abstract}
\begin{IEEEkeywords}
Column-layered decoding, decoder architecture, node-level candidate selection, non-binary LDPC codes, order-gap condition, shift network.
\end{IEEEkeywords}

\section{Introduction}
\label{sec:intro}
\IEEEPARstart{N}{on-binary} low-density parity-check (NB-LDPC) codes encode symbols over the finite field GF($q$). This symbol representation improves error correction but increases decoding cost. At moderate block lengths, NB-LDPC codes can achieve lower bit-error rates than binary LDPC codes of the same length in bits~\cite{davey-1998-low-density-parity,zhang-2011-efficient-partial-parallel,ferraz-2022-survey-high-throughput} and are robust to several types of channel impairment~\cite{chen-2012-high-throughput-efficient}. They are candidates for error correction in storage and space communications~\cite{toriyama-2018-nonbinary-ldpc-decoder,alvarez-2020-efficient-nb-ldpc}. Without truncation, variable and check nodes exchange costs for all $q$ symbols, and check processing combines candidates from different inputs~\cite{wymeersch-2004-log-domain-decoding,declercq-2007-decoding-algorithms-nonbinary}. The resulting computational load limits decoder throughput~\cite{park-2015-fully-parallel-nonbinary,choe-2022-high-throughput-non}. Practical decoders therefore retain only the few most reliable candidates per message and replace multiplications and sums with comparisons and minimum and maximum operations.

Prior work has reduced both the arithmetic of a check update and the volume of messages held between updates. On the arithmetic side, extended min-sum limits the candidate combinations by truncating each message to its most reliable entries and assigning a compensation value to the other symbols~\cite{declercq-2007-decoding-algorithms-nonbinary,voicila-2010-low-complexity-decoding}. Other methods simplify the combination itself. Min-max uses a maximum in place of a sum~\cite{savin-2008-min-max-decoding}, while trellis-based extended min-sum and simplified trellis min-max express a check output as a combination of a few deviations~\cite{li-2013-trellis-based-extended,lacruz-2015-simplified-trellis-min} and search for minima~\cite{pham-2022-efficient-first-four,one-minimum-only-trellis-decoder}. On the storage side, message compression reduces the data retained and exchanged between the two node types~\cite{reduction-complexity-nonbinary-ldpc-decoders,high-performance-ldpc-decoder-reduction}. Column-wise trellis min-max (CW-TMM) uses compression to save on-chip memory~\cite{choe-2025-area-efficient-non}; its column-layered form reconstructs the a posteriori probability (APP) message during each visit rather than storing it between visits~\cite{choe-2026-area-efficient-non}. Reducing the data combined or retained does not itself determine how candidates are selected for write-back.

In these layered decoders, the unit of write-back selection remains the individual variable-to-check (V2C) message. Under row layering, trellis-based extended min-sum and Hamming-distance trellis min-max (H-TMM) take the most reliable entries of each message~\cite{li-2013-trellis-based-extended,pham-2023-hamming-distance-trellis}, and CW-TMM takes its first two minima~\cite{choe-2025-area-efficient-non}. Under column layering, CW-TMM also selects independently for each V2C message~\cite{choe-2026-area-efficient-non}, so the number of selections per node visit equals the column weight. The edges share the candidates and their posterior costs, but each edge subtracts its own row's contribution to each candidate. The resulting V2C ranking can therefore differ from the posterior ranking. When write-back candidates are selected in parallel across edges, each edge's selection network searches the same candidate set.

Harb et al. used a single sort of bit reliabilities to generate several of the most reliable symbol values in parallel~\cite{harb-2019-parallel-generation-most} and presorted the full set of check-node inputs~\cite{harb-2016-pre-sorted-forward}. These approaches consolidate sorting in candidate generation and check processing, respectively, but leave repeated selection across the write-back edges of a node unchanged.

In the node-referenced column-layered decoder of~\cite{wang-2026-node-referenced-column}, using the current node decision as a shared reference gives each candidate the same deviation on all incident edges. Each row, however, derives its own check-to-variable (C2V) costs from its reference sum and a few single-deviation entries. A deviation can therefore rank differently across edges, and per-edge selection need not return the same pair on every edge.

A second source of redundant work lies in the alignment network. Full-column alignment shifts both halves even though only words in the active half reach the node processing units in that cycle.

The proposed column-layered NB-LDPC decoder addresses repeated edge selection and unnecessary full-column alignment. The node selects the decision and two alternatives by posterior cost. Each edge computes V2C costs for just these three symbols, quantizes the write-back costs of the two alternatives, and writes their entries back. Given the same input state for a visit, the two rules select the same pair if and only if the order-gap condition holds. Simulations use the signed margin from the order-gap boundary to characterize local disagreement and FER to assess its effect on complete frames.\par The hardware addresses these two sources of redundancy separately. Write-back selection reuses the pairwise comparisons made for the decision, avoiding a separate comparison network. Folding the active half-block offset into the shift amount makes some paths unnecessary. The read network keeps only paths that can deliver a word to an active slot, and the write network keeps only paths that can carry a result from one of those slots.

On all three codes studied, the node selects one pair per visit for all its incident edges instead of repeating the search on each edge. For the complete decoder, the 28~nm layout on the (837, 726) code achieves 2.8 times the highest area efficiency among the published implementations compared at the same 8-iteration limit.

Section~\ref{sec:bg} introduces the code class, channel representation, and node-referenced decoding model. The node-level selection rule and its order-gap condition follow in Section~\ref{sec:alg}. Section~\ref{sec:dec} evaluates the margin and FER by simulation. The hardware study in Section~\ref{sec:arch} covers the decoder architecture, shift-network merging and pruning, and implementation results. Section~\ref{sec:con} concludes the paper.

\section{Node-Referenced Column-Layered Decoding}
\label{sec:bg}

\subsection{Code Class and Decoding Model}
\label{sec:bg-model}
Layered decoding divides an iteration into successive layer updates, so later layers can use earlier results from the same iteration. Row-layered decoding treats each check row as a layer and updates the posterior probabilities of its neighboring variable nodes using the new C2V messages~\cite{rovini-2006-layered-decoding-non,high-throughput-trellis-based-layered}. Column-layered decoding treats each variable node as a layer; a visit collects C2V messages from the incident rows, makes a decision, and writes its effect back to those rows~\cite{zhang-2002-shuffled-belief-propagation,choe-2026-area-efficient-non}.

The code is defined over GF($q$), $q=2^p$, by a sparse parity-check matrix $\mathbf{H}=[h_{m,v}]$ with $M$ rows and $N$ columns. Field elements are $p$-bit vectors, and addition ($\oplus$) is bitwise XOR~\cite{davey-1998-low-density-parity}. A nonzero coefficient $h_{m,v}$ corresponds to an edge $(v,m)$ between check node $m$ and variable node $v$. Let $\mathcal{N}(m)$ denote the nonzero columns of row $m$ and $\mathcal{M}(v)$ the nonzero rows of column $v$. The column and row weights are $d_v$ and $d_c$, respectively. A column-layered visit uses two types of cost. For node $v$ and candidate $z$, the posterior cost is the sum of the channel cost $C^{\mathrm{ch}}_v(z)$ and the C2V costs $C_{m,v}(z)$ assigned to $z$ by the incident rows. Subtracting the local row contribution gives the V2C cost on edge $(v,m)$,
\begin{align}
Q(z)&=C^{\mathrm{ch}}_v(z)+\sum_{m\in\mathcal{M}(v)}C_{m,v}(z), \label{eq:app}\\
V_m(z)&=Q(z)-C_{m,v}(z). \label{eq:ext}
\end{align}

\begin{figure}[t]\centering\fig[80mm]{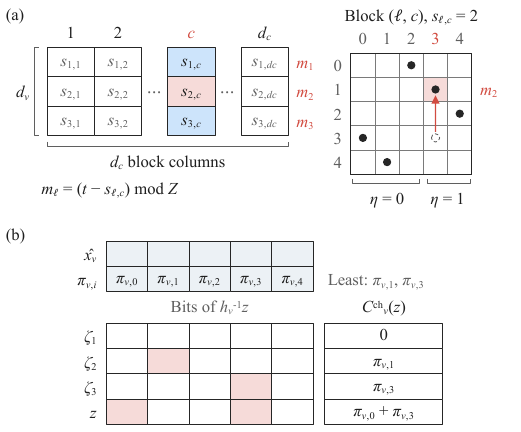}
\caption{Code and channel representation. (a) Block array and block $(\ell,c)$. (b) Candidate channel costs.}\label{fig:code}\end{figure}

For the quasi-cyclic codes considered here, $\mathbf{H}$ is a $d_v\times d_c$ array of $Z\times Z$ circulant permutation matrices. Its rows and columns of blocks are called block rows and block columns. The circulant permutation at block row $\ell$ and block column $c$ has shift $s_{\ell,c}$. It connects node $t$ of the block column to row $t-s_{\ell,c}$ of the block row, modulo $Z$. Each check consequently has exactly one edge in every block column, and distinct nodes within a block column connect to disjoint rows. Fig.~\ref{fig:code}(a) illustrates this mapping for $Z=5$, with $\eta$ indexing the two halves of the block column. The codes also have the same nonzero coefficient $h_v$ throughout a column, a property of non-binary quasi-cyclic codes constructed by array dispersion~\cite{zhou-2009-construction-non-binary}.

Replacing symbol $x_v$ at node $v$ with its image $z_v=h_vx_v$ reduces the check in row $m$ to the coefficient-free XOR
\begin{equation}
\bigoplus_{v\in\mathcal{N}(m)}z_v=0 .
\label{eq:image}
\end{equation}

The node obtains channel costs from its compressed channel information. With BPSK, the sign of each bit LLR gives one bit of the hard decision $\hat{x}_v$, and its magnitude gives the reliability of that bit. The decoder scales each received magnitude by the channel-cost factor before assigning a reliability level. For the two most reliable bits, it stores only their positions and assigns both the highest reliability level; for the others, it uses the stored levels. The level at bit $i$ of node $v$ maps to a positive integer bit cost $\pi_{v,i}$. The channel cost of image $z$ sums these costs over positions where $h_v^{-1}z$ differs from the hard decision~\cite{choe-2026-area-efficient-non},
\begin{equation}
C^{\mathrm{ch}}_v(z)=\sum_{i:\ [h_v^{-1}z]_i\neq[\hat{x}_v]_i}\pi_{v,i}.
\label{eq:chc}
\end{equation}
The three lowest-cost channel images in Fig.~\ref{fig:code}(b) are the hard-decision image $\zeta_1$ and the images $\zeta_2,\zeta_3$ obtained by flipping the lowest-cost bit and the second-lowest-cost bit, respectively.

\subsection{Node-Referenced Row State}
\label{sec:bg-base}
\begin{figure}[t]\centering\fig[80mm]{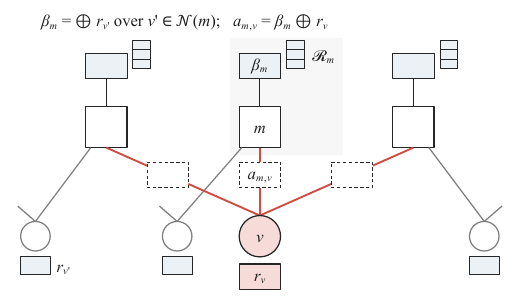}
\caption{Common node references on the Tanner graph.}\label{fig:tanner}\end{figure}

Following the row-state representation in~\cite{wang-2026-node-referenced-column}, node $v$ uses its current decision as the reference symbol $r_v$ shared by all its incident edges. Each row retains the sum of its reference symbols, the row syndrome $\beta_m$, rather than a separate message for each edge. When node $v$ reads row $m$, its own reference $r_v$ and the syndrome give the anchor symbol $a_{m,v}$,
\begin{equation}
\beta_m=\bigoplus_{v\in\mathcal{N}(m)}r_v,\qquad a_{m,v}=\beta_m\oplus r_v ,
\label{eq:fold}
\end{equation}
the image that satisfies the check when all other nodes use their references. The Tanner graph in Fig.~\ref{fig:tanner} distinguishes the stored references and row syndromes from the anchor formed at readout. If the node takes image $z$, the other nodes' deviations must sum to $z\oplus a_{m,v}$.

\begin{figure}[t]\centering\fig[80mm]{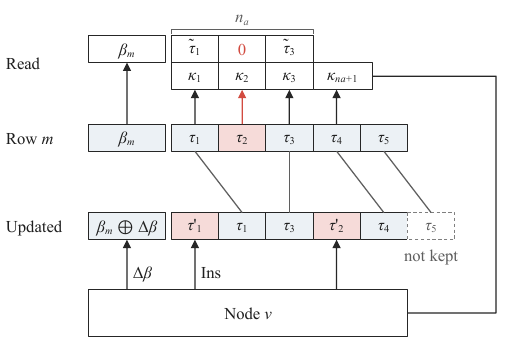}
\caption{Row readout and write-back during one node visit.}\label{fig:rowstate}\end{figure}

The row record $\mathcal{R}_m$ stores a few single-deviation entries in ascending order of quantized cost. Entry $(e_k,\tau_k,\kappa_k)$ gives the writer's column label, the deviation symbol, and its quantized cost. At readout for node $v$, the row checks the labels of the first $n_a$ entries against the node's block-column index $e_v$. For each match, it zeros the deviation symbol but leaves the cost unchanged, as in Fig.~\ref{fig:rowstate}. XOR combinations of the read deviations $\tilde{\tau}_1,\dots,\tilde{\tau}_{n_a}$ form the span $\mathcal{S}_m$. For a nonzero deviation $\tau$ in that span, $k_m(\tau)$ is the length of the shortest readout prefix that spans it. The row assigns cost
\begin{equation}
C_m(\tau)=\begin{cases}0, & \tau=0,\\ 2\kappa_{k_m(\tau)}, & \tau\in\mathcal{S}_m\setminus\{0\},\\ 2\varphi_m, & \tau\notin\mathcal{S}_m,\end{cases}
\label{eq:c2v}
\end{equation}
where the default cost $\varphi_m$ is the mean of $\kappa_{n_a}$ and the additional quantized cost $\kappa_{n_a+1}$, rounded up to an integer,
\begin{equation}
\begin{gathered}
\varphi_m=\mathrm{q}(\kappa_{n_a}+\kappa_{n_a+1}),\\
\mathrm{q}(x)=\min\big\{\kappa_{\max},\lfloor(x+1)/2\rfloor\big\},
\end{gathered}
\label{eq:floor}
\end{equation}
and $\mathrm{q}(\cdot)$ is a quantizer with step size 2 and saturation at $\kappa_{\max}$. Multiplication by 2 restores the original cost scale. As in relaxed min-max~\cite{cai-2013-relaxed-min-max}, a combination may use multiple entries from one edge; the default estimates the costs of unrepresented deviations, much like a compensation value in a truncated message~\cite{voicila-2010-low-complexity-decoding}. When $\beta_m=0$, the quantized costs used for reconstruction and the default cost are capped at $\kappa_{\mathrm{c}}$.

On a visit to node $v$, the candidate set $\mathcal{Z}_v$ comprises $\zeta_1$, $\zeta_2$, and $\zeta_3$ followed by the row anchors in row order. Removing duplicates leaves at most $3+d_v$ candidates. This sequence defines the candidate order used to break ties. Row $m$ assigns candidate $z$ the C2V cost $C_m(z\oplus a_{m,v})$. Substitution into~\eqref{eq:app} and~\eqref{eq:ext} gives
\begin{align}
Q(z)&=C^{\mathrm{ch}}_v(z)+\sum_{m\in\mathcal{M}(v)}C_m(z\oplus a_{m,v}),\; z\in\mathcal{Z}_v, \label{eq:belief}\\
V_m(z)&=Q(z)-C_m(z\oplus a_{m,v}). \label{eq:v2c}
\end{align}
The decision $r'_v$ is the candidate with the lowest posterior cost.

Initially each node takes the hard-decision image $\zeta_1$ as its reference and writes deviation $\zeta_2\oplus\zeta_1$ with cost $\mathrm{q}(C^{\mathrm{ch}}_v(\zeta_2))$ to its incident rows. Decoding stops before an iteration if all row syndromes are zero, or at the iteration limit $I_{\max}$. The decoded symbol at node $v$ is $h_v^{-1}r_v$.

\subsection{Per-Edge Candidate Selection}
\label{sec:bg-prior}
\begin{figure}[t]\centering\fig[80mm]{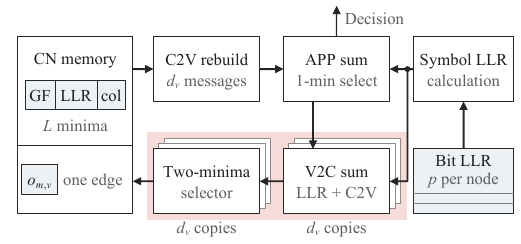}
\caption{A node visit in column-layered CW-TMM~\cite{choe-2026-area-efficient-non}.}\label{fig:ref}\end{figure}

In Fig.~\ref{fig:ref}, column-layered CW-TMM~\cite{choe-2026-area-efficient-non} stores the $L$ smallest entries of each row ($L$ minima) in check-node (CN) memory. Each entry contains a GF element, an LLR, and a column label (col). The memory also holds the first minimum element $o_{m,v}$ of each edge's V2C message. At each node visit, the decoder reconstructs the C2V messages of all incident rows from memory. It adds these messages to the channel message to form the APP message, then applies one-minimum (1-min) selection to obtain the decision. For write-back, each edge combines the channel message with the C2V messages from the other rows and selects the two minima of its own V2C message.

Each edge in the node-referenced model~\cite{wang-2026-node-referenced-column} excludes the decision symbol and selects the two candidates with the lowest V2C costs on that edge,
\begin{equation}
\big(b_{m,1},b_{m,2}\big)=\mathop{\mathrm{arg\,min}2}_{z\in\mathcal{Z}_v\setminus\{r'_v\}}V_m(z),
\label{eq:pair}
\end{equation}
with ties resolved by candidate order. Each incident row updates its syndrome by XOR with the reference change $\Delta\beta=r_v\oplus r'_v$. The selected candidates are written as deviations $\tau'_j=b_{m,j}\oplus r'_v$ for $j=1,2$. The insertion operator $\mathrm{Ins}$ in Fig.~\ref{fig:rowstate} removes the writer's old entries, merges the remaining and incoming entries by quantized cost, and retains the first $n_s$. At equal cost, retained entries precede new ones, and new entries keep their input order.

During a node visit, the $d_v$ incident edges share the candidate set, posterior costs, and decision in~\eqref{eq:belief} and~\eqref{eq:v2c}. In the per-edge scheme in Fig.~\ref{fig:select}(a), however, each edge forms $|\mathcal{Z}_v|$ V2C costs for its own write-back search. With all edges processed in parallel, each additional edge adds another set of cost calculations and another selection network. Selecting once at the node using $Q$ removes the repeated search. Whether it preserves the write-back symbols depends on their order after subtraction of the individual row contributions.

\section{Node-Level Candidate Selection and the Order-Gap Condition}
\label{sec:alg}

\subsection{From Per-Edge to Node-Level Selection}
\label{sec:alg-mech}
\begin{figure}[t]\centering\fig[80mm]{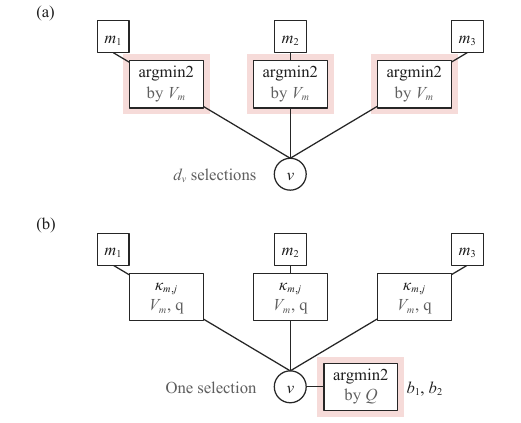}
\caption{Write-back selection (a) per edge and (b) per node.}\label{fig:select}\end{figure}

Node-level selection moves the choice of write-back symbols from the edges to the node. Both rules choose the decision by posterior cost. In Fig.~\ref{fig:select}(b), the node also uses that ordering to select the two alternatives once for all edges:
\begin{equation}
r'_v=\mathop{\mathrm{arg\,min}}_{z\in\mathcal{Z}_v}Q(z),\qquad (b_1,b_2)=\mathop{\mathrm{arg\,min}2}_{z\in\mathcal{Z}_v\setminus\{r'_v\}}Q(z),
\label{eq:alt}
\end{equation}
with ties resolved by candidate order. As in per-edge selection, the node computes C2V and posterior costs for all candidates before making its decision. In place of the search in \eqref{eq:pair}, each edge computes V2C costs only for the decision and the two shared alternatives to obtain its own write-back costs.

For any two candidates $x$ and $y$, all edges share the posterior-cost difference. By~\eqref{eq:v2c}, each edge need only subtract its own row's C2V-cost difference from this shared value, giving
\begin{equation}
\begin{aligned}
&V_m(x)-V_m(y)=\big[Q(x)-Q(y)\big]\\
&\qquad-\big[C_m(x\oplus a_{m,v})-C_m(y\oplus a_{m,v})\big].
\end{aligned}
\label{eq:diff}
\end{equation}
Setting $x=b_j$ and $y=r'_v$ gives the differential cost of an alternative relative to the decision,
\begin{equation}
\delta_{m,j}=V_m(b_j)-V_m(r'_v),
\label{eq:delta}
\end{equation}
for $j=1,2$. The node computes two posterior-cost differences, and each edge computes two local row-cost differences.

After the local row contribution is subtracted, alternative $b_j$ can cost less on that edge than the new decision. To keep write-back costs nonnegative, the decoder clips negative differences to zero and quantizes the result as
\begin{equation}
\kappa_{m,j}=\mathrm{q}\big(\max\{\delta_{m,j},0\}\big).
\label{eq:quant}
\end{equation}
Edge $(v,m)$ writes the two entries $(e_v,\,b_j\oplus r'_v,\,\kappa_{m,j})$, $j=1,2$, in quantized-cost order. Per-edge selection uses the same costing and insertion rules, replacing the shared $b_j$ with the edge's own $b_{m,j}$ from~\eqref{eq:pair}.

\subsection{Order-Gap Condition}
\label{sec:alg-gap}
For a fixed input state at a node visit, the per-edge rule ranks the nondecision candidates on edge $(v,m)$ by V2C cost, with ties resolved by candidate order. The per-edge rule in \eqref{eq:pair} selects the node's pair $\{b_1,b_2\}$ if and only if both $b_1$ and $b_2$ precede every remaining nondecision candidate on that edge. For either node-selected alternative $b$ and any such remaining candidate $z$, \eqref{eq:diff} shows that $b$ precedes $z$ if and only if
\begin{equation}
Q(z)-Q(b)>C_m(z\oplus a_{m,v})-C_m(b\oplus a_{m,v}),
\label{eq:edge}
\end{equation}
or equality holds and $b$ comes first in candidate order.

\begin{figure}[t]\centering\fig[80mm]{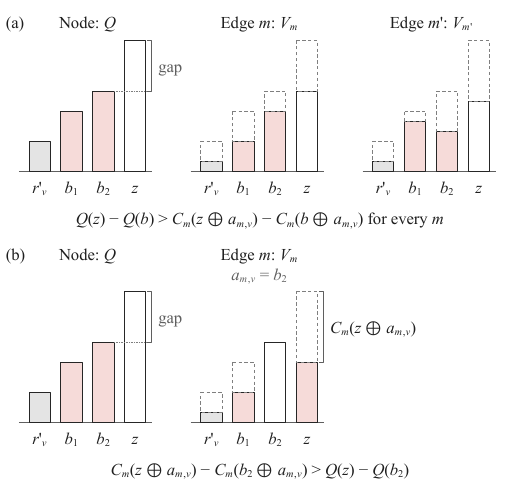}
\caption{The order-gap condition (a) holds and (b) fails.}\label{fig:example}\end{figure}

All $d_v$ edges share the posterior-cost gap and tie-breaking order for a given pair, so the condition holds on every edge if and only if it holds for the largest row-wise C2V-cost difference. For the selections to agree, each such pair $b$ and $z$ must satisfy
\begin{equation}
Q(z)-Q(b)>\max_{m\in\mathcal{M}(v)}\big[C_m(z\oplus a_{m,v})-C_m(b\oplus a_{m,v})\big],
\label{eq:lemma}
\end{equation}
or attain equality with $b$ preceding $z$ in candidate order. This is the order-gap condition. When it holds, every edge selects the node's two alternatives after subtracting its own row contribution, as in Fig.~\ref{fig:example}(a). If any pair fails the condition, at least one edge selects a different set.

A single row can violate \eqref{eq:lemma}, as illustrated in Fig.~\ref{fig:example}(b). When the anchor of row $m$ is an alternative $b$, the row contributes $C_m(0)=0$ to its cost. If the contribution to an unselected candidate $z$ exceeds the posterior-cost gap, subtracting the row contribution ranks $z$ ahead of $b$ on that edge. The write-back sets then differ, but the decision is unchanged for the same input state because both rules use the same posterior costs and tie-breaking order.

The condition constrains which two alternatives are selected, not their relative order. Each edge still orders its write-back entries by its own costs. If the candidate set contains only the three channel images, excluding the decision leaves just two candidates, so both rules select the same pair.

\subsection{Computational Savings and Effect of the Approximation}
\label{sec:alg-gain}

Computational savings do not depend on whether the order-gap condition holds. In the edge-parallel implementation of Table~\ref{tab:ops}, one selection from the posterior ordering replaces $d_v$ searches by V2C cost. The comparisons used for the decision already establish the posterior ordering; extracting the two alternatives still requires rank selection, but no second set of cost comparisons. Each edge evaluates three symbols rather than $|\mathcal{Z}_v|$ and still submits two entries with its own costs for insertion.

\begin{table}[t]\centering\footnotesize\setlength{\tabcolsep}{3pt}
\caption{Computations per node visit for the two selection rules}\label{tab:ops}
\begin{tabular}{L{0.35\columnwidth}L{0.27\columnwidth}L{0.30\columnwidth}}
\toprule
Operation & Per-edge selection & Node-level selection \\
\midrule
Selection metric & $V_m$ per edge & Node cost $Q$ \\
Alternative selections & $d_v$ (one per edge) & 1 (all edges) \\
V2C costs per edge & $|\mathcal{Z}_v|$ & 3 \\
Ranking comparisons & Separate per edge & Shared with decision \\
Entries for insertion & 2 per edge & 2 per edge \\
\bottomrule
\end{tabular}
\end{table}

A disagreement on one edge need not propagate to the next visit. In a recorded visit to node 0, the node selects symbols 6 and 4, whereas row 13 would select 6 and 5 by its own costs. The entries for symbols 4 and 5 have quantized costs of 30 and 24, respectively. Both exceed the last retained entry's cost of 9, so the resulting record on that row is the same under either rule.

Thus a failed order-gap test identifies a local difference in candidate selection, not a frame error. Section~\ref{sec:dec} measures how often edges disagree and how close they lie to the order-gap boundary, then compares decoding outcomes on identical frames.

\section{Simulation Results for Node-Level Selection}
\label{sec:dec}

\subsection{Experimental Design}
\label{sec:dec-setup}
The simulations compare the rules at two levels. At each edge visit in the node-level decoder, both rules are evaluated on the same state to determine whether they select different pairs. The disagreement fraction is measured for each code and SNR. For the frame-level comparison, by contrast, each rule is used throughout decoding, allowing differences in row updates to propagate to later visits.

Each incident edge counts as one edge visit when its node is visited. For edge $(v,m)$, the margin is the smallest cost advantage of a node-selected alternative over an unselected nondecision candidate after subtracting the row contribution. From~\eqref{eq:edge}, this margin is
\begin{equation}
\begin{aligned}
\mu_{v,m}=\min_{b,\,z}\Big(&\big[Q(z)-Q(b)\big]\\
&-\big[C_m(z\oplus a_{m,v})-C_m(b\oplus a_{m,v})\big]\Big),
\end{aligned}
\label{eq:margin}
\end{equation}
where $b$ ranges over the two alternatives and $z$ over the remaining nondecision candidates. A positive margin preserves the node's pair; a negative margin means an unselected candidate has overtaken a selected one. At zero, the edge disagrees exactly when $z$ precedes $b$ for at least one minimizing pair. With only three candidates, excluding the decision leaves the same two alternatives under both rules. These visits count toward the total but have no margin.

The three GF(32) codes in Table~\ref{tab:codes} use $31\times31$ circulant permutation matrices. Compared with the (837, 726) code used in hardware, the (775, 634) code has a similar rate but a column weight of 6, testing a selection shared by more edges. The (496, 385) code retains a column weight of 4 while varying length and rate. Both weight-4 codes use the default channel-cost factor of 1.5. The weight-6 code uses the same factor after scaling its default of 2.5 by 0.6. Simulations use BPSK over an AWGN channel, with $E_{\mathrm{b}}/N_0$ as the SNR and 6-bit quantization of each received bit value. The fixed-point model matches the hardware's quantization, arithmetic, and read/write timing. It runs at most 8 iterations and stops early when all checks are satisfied.

\begin{table}[t]\centering\footnotesize\setlength{\tabcolsep}{2.4pt}
\caption{Comparison of node-level and per-edge candidate selection on three GF(32) codes}\label{tab:codes}
\begin{tabular}{L{0.29\columnwidth}L{0.20\columnwidth}L{0.19\columnwidth}L{0.24\columnwidth}}
\toprule
 & (837, 726) & (775, 634) & (496, 385) \\
\midrule
$d_v$, $d_c$ & 4, 27 & 6, 25 & 4, 16 \\
Code rate & 0.87 & 0.82 & 0.78 \\
Role & Implemented & Higher $d_v$ & Shorter, lower rate \\
Pair disagreement\newline SNR range & 4.1--4.9\%\newline 3.8--4.4~dB & 6.2--6.8\%\newline 3.8--4.2~dB & 4.9--5.5\%\newline 3.4--3.8~dB \\
FER (edge/node) & 98.8--101.7\% & 99.5--101.6\% & 99.6--102.2\% \\
\bottomrule
\end{tabular}
\end{table}

To isolate write-back selection, the same decoder processes identical input frames using either the node-level selection rule in \eqref{eq:alt} or the per-edge selection rule in \eqref{eq:pair}~\cite{wang-2026-node-referenced-column}, with all other settings unchanged. For each operating point, the paired frame outcomes give the ratio of per-edge to node-level FER and its pointwise 95\% score interval~\cite{nam-2002-matched-ratio}.\par A separate comparison with existing decoders assesses the error-correction performance of the complete decoder. The comparators are row- and column-layered CW-TMM (RL CW-TMM and CL CW-TMM)~\cite{choe-2025-area-efficient-non,choe-2026-area-efficient-non}, H-TMM~\cite{pham-2023-hamming-distance-trellis}, minimal-set trellis min-max (MS-TMM)~\cite{pham-2021-minimal-set-trellis}, and row-layered min-max (RL Min-Max) without trellis truncation~\cite{savin-2008-min-max-decoding}. The layered $q$-ary sum-product algorithm (QSPA)~\cite{davey-1998-low-density-parity} provides a performance reference. The iteration limit is 10 for CL CW-TMM and 8 for all other decoders. For the (837, 726) and (775, 634) codes, the six comparator curves are taken from~\cite{wang-2026-node-referenced-column}.

\subsection{Order-Gap Margins and FER}
\label{sec:dec-fer}
\begin{figure}[t]\centering\fig{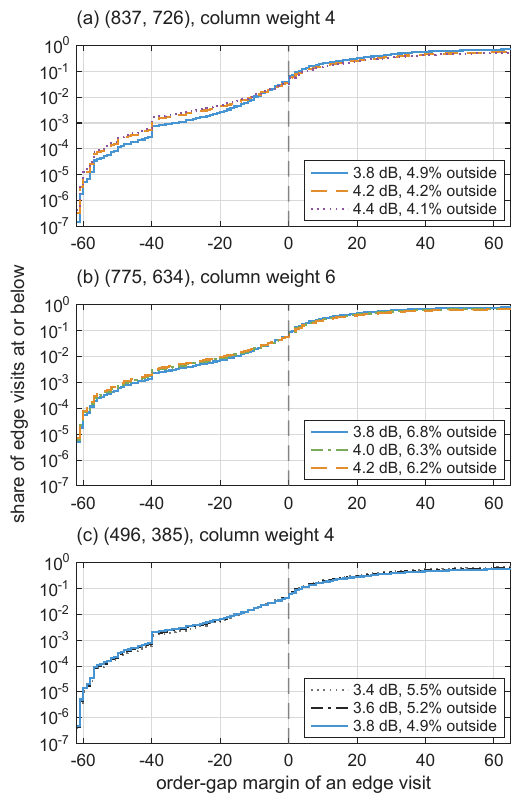}
\caption{Cumulative order-gap margin distributions for the (837, 726), (775, 634), and (496, 385) codes in (a), (b), and (c), respectively.}\label{fig:margin}\end{figure}

At a margin threshold $k$, the ordinate $F(k)$ in Fig.~\ref{fig:margin} gives, on a logarithmic scale, the fraction of all simulated edge visits with margin at most $k$. For integer margins, $F(-1)$ is the negative-margin fraction; \textit{outside} also includes disagreements at zero. On each curve, $[F(-1)-F(-11)]/F(-1)$ gives the share of negative margins from $-10$ to $-1$, which ranged from 64\% to 79\%.

\begin{figure}[!tp]\centering\fig{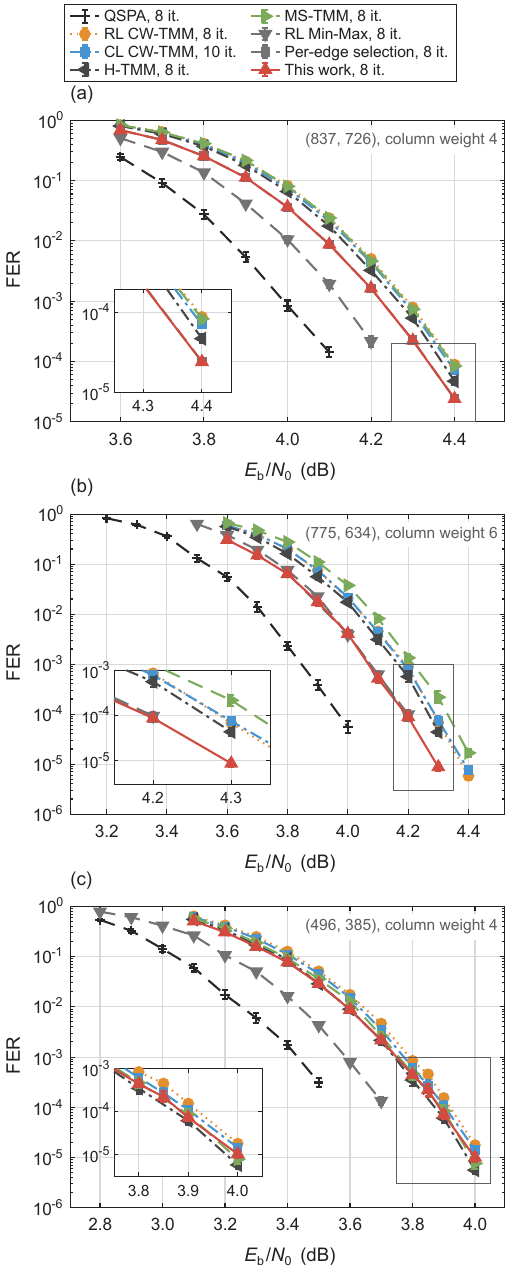}
\caption{Decoder FERs for the (837, 726), (775, 634), and (496, 385) codes in (a), (b), and (c), respectively.}\label{fig:fer}\end{figure}

The two selection rules disagreed less often as $E_{\mathrm{b}}/N_0$ increased. For the (837, 726) code, the simulation counts show that visits with only three candidates accounted for 17.6\% of all edge visits at 3.8~dB and 38.1\% at 4.4~dB. The two rules must agree when only two nondecision candidates remain, so the growing share of three-candidate visits helps explain the decline in disagreement. The two $d_v=4$ codes span different SNR ranges but both had about 4.9\% disagreement at 3.8~dB, compared with about 6.8\% for the $d_v=6$ code. One possible explanation is that more neighboring rows can supply more distinct candidates that could enter the pair after a row's contribution is subtracted.

\begin{figure}[t]\centering\fig{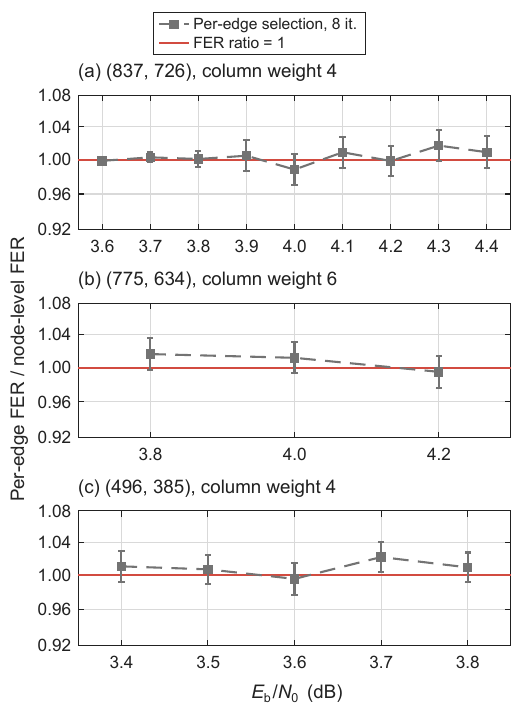}
\caption{FER ratio of per-edge to node-level selection for the (837, 726), (775, 634), and (496, 385) codes in (a), (b), and (c), respectively.}\label{fig:rel}\end{figure}

Despite the local disagreements, the two FER curves in Fig.~\ref{fig:fer} nearly coincide at the shared operating points for each code. The paired comparison in Fig.~\ref{fig:rel} detected no FER difference at 16 of 17 points. At 3.7~dB on the (496, 385) code, per-edge selection produced 2.2\% more frame errors than node-level selection (95\% FER-ratio interval: 1.004--1.041).

In the comparison of complete decoders, both published CW-TMM variants had higher simulated FERs than the node-level decoder at every shared operating point on all three codes. H-TMM and MS-TMM also had higher FERs on the first two codes. On the (496, 385) code, H-TMM had a similar FER from 3.5 to 3.7~dB and a lower FER from 3.8 to 4.0~dB. MS-TMM had a lower FER only at 4.0~dB. RL Min-Max had a lower FER on the (837, 726) and (496, 385) codes, but a comparable or slightly higher FER on the (775, 634) code.

\subsection{Evaluation Findings and Implications for Hardware}
\label{sec:dec-sum}
For a given node state, both write-back rules use the same posterior ranking and hence give the same decision. When only two nondecision candidates remain, the write-back pair is also fixed. With more candidates, subtracting a row's contribution can change their ranking and hence the pair selected on that edge.

A local difference can affect later visits only if it changes the row record. In the example in Section~\ref{sec:alg-gain}, neither differing entry is retained, so the next visit reads the same record. At every tested point, however, each rule decoded some frames that the other did not. The paired comparison in Fig.~\ref{fig:rel} showed no consistent FER advantage from ranking candidates by V2C cost on each edge.

These results support selecting write-back symbols at the node and computing their costs separately on each edge. In the architecture of Section~\ref{sec:arch}, one search per node visit supplies a common symbol pair to all incident edges. Each edge still accounts for its own row contribution, so the same symbol can carry different write-back costs in different rows. Once the pair is known, each edge needs V2C costs only for that pair and the decision symbol.

\section{Decoder Architecture and Implementation}
\label{sec:arch}

\subsection{Architecture and Functional Units}
\label{sec:arch-top}
\begin{figure}[t]\centering\fig[80mm]{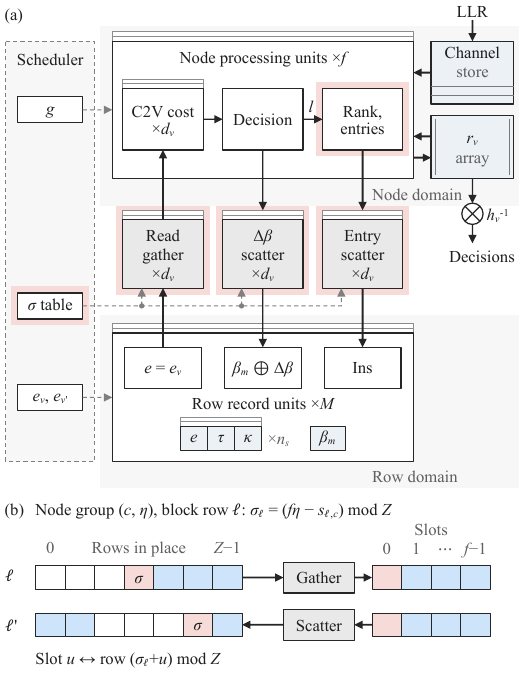}
\caption{Decoder architecture. (a) Functional units. (b) Block-row windows and slots for one node group.}\label{fig:arch}\end{figure}

The decoder retains the node-referenced row state and the 8-stage pipeline schedule of~\cite{wang-2026-node-referenced-column}. Fig.~\ref{fig:arch}(a) shows $f=\lceil Z/2\rceil$ node processing units, one per slot. The shift network aligns these slots in the node domain with the corresponding rows in the row domain. The channel store uses memory macros for information read only during decoding, while the reference array uses flip-flops for symbols read and written on every visit. In the row record array, each row record unit updates its syndrome and entries in place.

Each cycle, the 8-stage pipeline accepts one half of block column $c$ with group index $g$ increasing across iterations. Half $\eta$ (0 or 1) starts at node $f\eta$ and occupies up to $f$ slots in node order. Channel cost search (CCS) and masked record read (MRR) supply basis and candidate formation (BCF) and C2V cost reconstruction (CCR). Between posterior cost and decision (PCD) and syndrome update and write-back selection (SWS), each node processing unit registers the pairwise decision-comparison bits $l$ and reuses them in the next cycle to select $b_1$ and $b_2$ in \eqref{eq:alt} by rank, without comparing candidate costs again. Per-edge write-back quantization (WBQ) uses the decision as the cost reference in~\eqref{eq:quant}; entry write-back (EWB) returns the two alternatives with their edge-specific costs.

On the read path, the shifters align row words with the nodes. Because a row masks the reading node's own deviations, the word carries deviation symbols, quantized costs, and the syndrome but no column labels. Its width is
\begin{equation}
W_{\mathrm{r}}=n_a\,(p+w_\kappa)+w_\kappa+p ,
\label{eq:word}
\end{equation}
where $w_\kappa$ is the quantized cost width. Two sets of write shifters return updates to the corresponding rows. The $p$-bit syndrome change is ready at decision time; the two $(p+w_\kappa)$-bit entries require quantization and are written 2 stages later. Group $g$ reads before group $g-4$ writes its syndrome update and group $g-6$ writes its entries at cycle end. It therefore sees updates through groups $g-5$ and $g-7$, respectively. The scheduler supplies the shift amount for the group on each path and the column labels needed for row readout and entry write-back.

\subsection{Shift-Network Merging and Pruning}
\label{sec:arch-shift}
As illustrated in Fig.~\ref{fig:arch}(b), the read path gathers words from each block row into the active slots, and the write path scatters the results back to the same rows. In block row $\ell$, active slot $u$ of group $(c,\eta)$ reads and writes row
\begin{equation}
\rho_\ell(u)=(f\eta+u-s_{\ell,c})\bmod Z .
\label{eq:row}
\end{equation}
Cyclic shifters commonly perform this alignment~\cite{choe-2026-area-efficient-non}. An alternative fixes the global shuffle network throughout decoding and uses local switches between nodes for interlayer permutations~\cite{zhang-2012-network-efficient-nonbinary}.

The full-width read path cyclically shifts all $Z$ words but uses only those for the active half; the write path first places the results according to $\eta$ and then shifts them back. Folding the half-column offset $f\eta$ into the block shift $s_{\ell,c}$ gives the group shift $\sigma_{\ell,c,\eta}$, so \eqref{eq:row} becomes
\begin{equation}
\begin{gathered}
\sigma_{\ell,c,\eta}=(f\eta-s_{\ell,c})\bmod Z,\\
\rho_\ell(u)=(u+\sigma_{\ell,c,\eta})\bmod Z .
\end{gathered}
\label{eq:amount}
\end{equation}
Both halves now use the same set of slots, with each active slot still reading and writing the same row as before. Storing a shift amount for each half enlarges the scheduler's constant table from $d_c$ to $2d_c$ entries per block row.

\begin{figure}[t]\centering\fig[80mm]{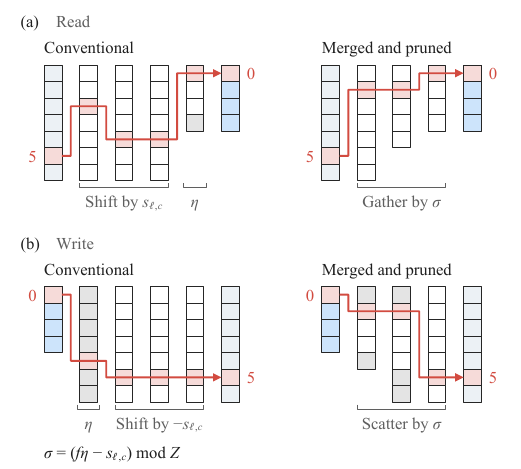}
\caption{Merging and pruning on the (a) read and (b) write paths.}\label{fig:shift}\end{figure}

Pruning follows the positions reachable at each shift stage. The read shifter processes the shift-amount bits from most to least significant. After the $2^{i}$ stage, the remaining stages can shift by at most $2^{i}-1$ more positions. A word destined for one of the $f$ slots must lie in those slots or the following $2^{i}-1$ positions. The stage therefore needs only
\begin{equation}
n_i=\min\big(Z,\ f+2^{i}-1\big)
\label{eq:keep}
\end{equation}
positions. The write shifter processes bits from least to most significant and retains only positions reachable from an input slot by that stage. A position with one source passes its data directly, with the valid bit gating the write. In Fig.~\ref{fig:shift}, for example, $Z=7$ and $f=4$. With $s_{\ell,c}=6$ and $\eta=1$, slot 0 reads from row 5 and writes back to row 5 in both networks.

\begin{figure}[t]\centering\fig[80mm]{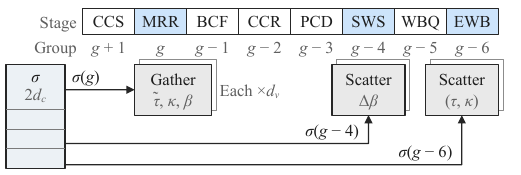}
\caption{Shift amounts for three sets of shifters in the same cycle.}\label{fig:network}\end{figure}

At the implemented dimensions ($Z=31$, $f=16$), merging and pruning primarily remove positions where a word multiplexer selects between two input sources. The read-side multiplexer count falls from 170 to 106 and the write-side count from 155 to 91. The three shifter sets in Fig.~\ref{fig:network} serve different node groups in the same cycle. Each looks up its group's block column and half-block in the same table of shift amounts.

\begin{figure}[t]\centering\fig[80mm]{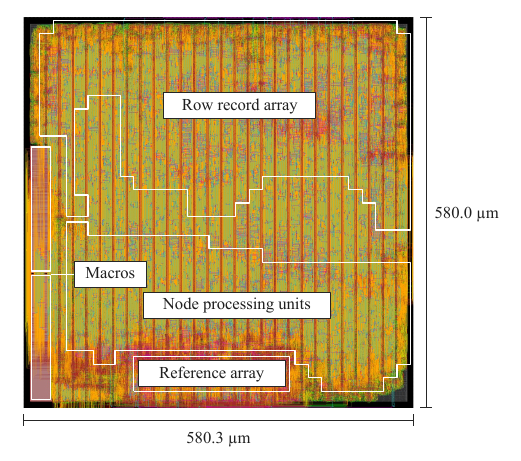}
\caption{Decoder layout (28~nm, 0.34~mm$^2$).}\label{fig:layout}\end{figure}

\begin{table}[t]\centering\footnotesize\setlength{\tabcolsep}{3pt}
\caption{Comparison With Published Implementations}\label{tab:cmp}
\begin{tabular}{@{}lcccc@{}}
\toprule
 & \multicolumn{2}{c}{CW-TMM} & H-TMM & This work \\
 & CL~\cite{choe-2026-area-efficient-non} & RL~\cite{choe-2025-area-efficient-non} & \cite{pham-2023-hamming-distance-trellis} & \\
\midrule
Code & (7440,6696) & (837,726) & (837,726) & (837,726) \\
Result & Chip & Layout & Layout & Layout \\
Node\,(nm) & 28 & 28 & 90 & 28 \\
Supply\,(V) & 1.1 & 1.15 & -- & 0.9 \\
Iter.\ limit & 10 & 8 & 8 & 8 \\
Area\,(mm$^2$) & 1.32 & 0.47 & 6.00 & 0.34 \\
Clock\,(MHz) & 500 & 850 & 556 & 800 \\
Cycles/frame & 3,800 & 1,185 & 1,279 & 551 \\
Info. tput.\,(Gb/s) & 4.41 & 2.61 & \est{1.58} & 5.27 \\
Area eff.$^{\dagger}$ & 3.34 & 5.56 & 0.26 (2.72) & 15.7 \\
Energy\,(pJ/b) & 119 & 223 & -- & 48.5 \\
\bottomrule
\end{tabular}\par\smallskip
\parbox{0.96\columnwidth}{\footnotesize $^{\dagger}$Information throughput per unit area (Gb/s/mm$^2$). Only the parenthesized H-TMM value is scaled to 28~nm by $(90/28)^2$. CL CW-TMM uses core area including memory. The proposed layout uses die area; its energy per information bit is estimated. $^{*}$Reported coded throughput times code rate.}
\end{table}

\begin{figure}[!tb]\centering\fig{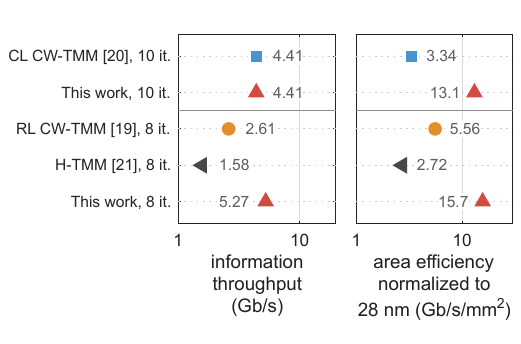}
\caption{Information throughput and area efficiency at matched iteration limits.}\label{fig:matched}\end{figure}

\subsection{Implementation Results and Comparison}
\label{sec:res-impl}
The decoder implements the (837, 726) GF(32) code, whose parity-check matrix is a $4\times27$ array of $31\times31$ circulant permutation matrices, with $N_g=54$ node groups per iteration. Quantized costs use $w_\kappa=5$~bits. The saturation limit is $\kappa_{\max}=31$, with $\kappa_{\mathrm{c}}=15$; each row stores $n_s=6$ entries and supplies the symbols and costs of the first $n_a=4$, plus the cost of the fifth. The 28~nm CMOS layout uses regular-threshold standard cells and occupies a die area of 0.34~mm$^2$ (Fig.~\ref{fig:layout}). After detailed routing, the layout meets the 800~MHz timing target at the typical process corner, 0.9~V, and 25~$^{\circ}$C.

With the decoder running to its iteration limit $I_{\max}$, each frame takes
\begin{equation}
T_{\mathrm{dec}}=N_gI_{\max}+(D-1)
\label{eq:cycles}
\end{equation}
decoding cycles, where $D=8$ is the number of stages. At 8 iterations, the implementation takes $T_{\mathrm{dec}}=439$ decoding cycles; adding 112 cycles for input and the transition to decoding gives $T_{\mathrm{frame}}=551$ cycles per frame. Information throughput is
\begin{equation}
\Theta=\frac{Kpf_{\mathrm{clk}}}{T_{\mathrm{frame}}}=\frac{726\times5\times800\ \text{MHz}}{551}=5.27\ \text{Gb/s},
\label{eq:thr}
\end{equation}
where $K=726$ is the number of information symbols per frame and $f_{\mathrm{clk}}$ is the clock frequency. The 16 node processing units and 124 row record units occupy 21.6\% and 22.2\% of the die, respectively. Post-layout power was estimated at 255.6~mW using activity from gate-level simulation at $E_{\mathrm{b}}/N_0=4.0$~dB. At the calculated information throughput, the corresponding energy is 48.5~pJ per information bit. Die-area efficiency is 15.7~Gb/s/mm$^2$.

Both layouts use the same node-level decoder design, with a full-width shift network in one and a merged and pruned network in the other. The implementation flow, clock target, and cycles per frame were unchanged. Even with the larger shift table, the merged and pruned design used about 4.3\% less die area. Of the reduction in cell area, 96\% came from the shifters and readout logic. Each of the three shifter sets has one shifter in each of $d_v$ block rows. Word width grows with $p=\log_2 q$ according to~\eqref{eq:word}, whereas $Z$ and $f$ alone determine the positions that can be removed. Consequently, the number of bit-level selectors saved scales with $d_v$ and word width.

On the (837, 726) code at an 8-iteration limit, the proposed decoder takes 551 cycles per frame, versus 1,185 for row-layered CW-TMM and 1,279 for H-TMM (Table~\ref{tab:cmp}). Their respective area efficiencies are 15.7, 5.56, and 2.72~Gb/s/mm$^2$, with the H-TMM area efficiency scaled from 90 to 28~nm. The proposed layout thus reaches 2.8 times the higher reference value. Fig.~\ref{fig:matched} separately gives a 10-iteration projection for comparison with the longer-code chip.

\section{Conclusion}
\label{sec:con}
Node-level candidate selection and half-column alignment reduce two kinds of redundant work in the node-referenced column-layered NB-LDPC decoder. The node uses posterior cost to select the decision and two alternatives once, while each edge derives its write-back costs from its own V2C costs. The order-gap condition gives the exact criterion for all edges to select those same two alternatives on a given visit. The alignment network incorporates the half-block offset into the shift amount. Pruning then retains only the read paths leading to active slots and the write paths reachable from them.

On each of the three simulated GF(32) codes, the rules selected different write-back pairs on fewer than 7\% of edge visits. Across the 17 paired operating points, the FER curves nearly coincided, with each rule giving the lower FER at some points. This supports choosing the pair once per node rather than searching every incident edge.\par For the (837, 726) code, the 28~nm layout occupies 0.34~mm$^2$. At 0.9~V and 800~MHz, its calculated information throughput is 5.27~Gb/s and its estimated energy is 48.5~pJ per information bit. With the candidate-selection rule held fixed, merging and pruning reduce die area by 4.3\% relative to full-column alignment. In the comparison with published decoders on the same code, the proposed layout achieves at least 2.8 times their area efficiency at the common 8-iteration limit.

\makeatletter\let\NBLthebibliography\thebibliography
\renewcommand{\thebibliography}[1]{\NBLthebibliography{#1}\widowpenalty=10000\clubpenalty=10000\@clubpenalty=10000}
\makeatother
\IEEEtriggeratref{15}
\bibliographystyle{IEEEtran}
\bibliography{references}

\end{document}